\documentclass[11pt,a4paper]{article}
\usepackage[margin=2.8cm]{geometry}
\usepackage[utf8]{inputenc}
\usepackage[T1]{fontenc}
\usepackage{lmodern}
\usepackage{amsmath,amssymb,amsthm}
\usepackage{enumitem}
\usepackage[colorlinks=true,linkcolor=blue,citecolor=blue,urlcolor=blue]{hyperref}

\newtheorem{theorem}{Theorem}[section]
\newtheorem{lemma}[theorem]{Lemma}
\newtheorem{proposition}[theorem]{Proposition}
\newtheorem{corollary}[theorem]{Corollary}
\theoremstyle{definition}
\newtheorem{definition}[theorem]{Definition}

\theoremstyle{remark}
\newtheorem{remark}[theorem]{Remark}

\newcommand{\St}{\mathcal{S}}
\newcommand{\nperp}{\not\perp}

\title{A characterization of quantum logics admitting
simultaneous extensions of states}

\author{%
Dominika Bure\v{s}ov\'{a}\\[2pt]
{\small Department of Cybernetics, Faculty of Electrical Engineering}\\
{\small Czech Technical University in Prague, Czech Republic}\\
{\small\texttt{buresdo2@fel.cvut.cz}}
\and
Jan \v{S}evic\\[2pt]
{\small Industrial Informatics Department,}\\
{\small Czech Institute of Informatics, Robotics and Cybernetics}\\
{\small and Faculty of Electrical Engineering}\\
{\small Czech Technical University in Prague, Czech Republic}\\
{\small\texttt{jan.sevic@cvut.cz}}
}

\date{\today}

\begin{document}

\maketitle

\begin{abstract}
Let $L$ be a quantum logic (an orthomodular poset), let $A$ and $B$ be Boolean
subalgebras of $L$, and let $s_1$ and $s_2$ be states on $A$ and $B$, respectively.
A state $s$ on $L$ extending both $s_1$ and $s_2$ can only exist if the pair
$s_1,s_2$ is \emph{well conditioned}, i.e.\ $s_1(a)\le s_2(b)$ whenever $a\in A$,
$b\in B$ and $a\le b$. We prove that every well-conditioned pair of states admits a
simultaneous extension over $L$ if and only if $L$ is \emph{$0$--$1$ distinguishing},
that is, for any $u,v\in L$ with $u\not\le v$ there is a state $s$ on $L$ with
$s(u)=1$ and $s(v)=0$. This settles a conjecture from our earlier work, where the
sufficiency was established only for logics with a rich supply of two-valued states
(equivalently, for set-representable logics). The proof reduces the finite case to
Gale's supply--demand theorem for bipartite graphs, in which Hall's condition turns
out to be exactly the well-conditioning, and passes to the general case by
compactness of the state space. As a by-product we obtain a new proof of the
classical Boolean result on simultaneous extensions of finitely additive measures.
\end{abstract}



\section{Introduction}

In the quantum-logic approach to the foundations of quantum mechanics, the events of
a quantum experiment form an orthomodular poset, called a \emph{quantum logic}, and
the states of the physical system are modelled by states (finitely additive
probability measures) on this structure; see e.g.\
\cite{GudderBook,Kalmbach,PtakPulmannova}. Boolean subalgebras of a logic $L$
correspond to ``classical'' sub-experiments, in which all events are mutually
compatible. A natural question is the following. Suppose that two classical
sub-experiments, described by Boolean subalgebras $A$ and $B$ of $L$, are each
equipped with a state, $s_1$ on $A$ and $s_2$ on $B$. When is there a single state
$s$ on the whole logic $L$ which restricts to $s_1$ on $A$ and to $s_2$ on $B$?

An obvious necessary condition is that $s_1$ and $s_2$ respect the order relations
between $A$ and $B$: if $a\in A$, $b\in B$ and $a\le b$, then $s_1(a)\le s_2(b)$.
Following~\cite{BPS}, we call such a quadruple $A,B,s_1,s_2$ \emph{well conditioned},
and we say that $L$ \emph{allows for simultaneous extensions of states} if every
well-conditioned quadruple admits a common extension. For Boolean algebras the
answer is classical: every Boolean algebra allows for simultaneous extensions of
states (see \cite[Th.~3.6.1]{RaoRao} and also~\cite{HornTarski}). For general logics
the situation is different. A logic may have no states at all~\cite{Greechie}, and
even the projection lattice $L(H)$ of a Hilbert space $H$ with $\dim H\ge 3$ does
not allow for simultaneous extensions of states (Remark~\ref{rem:LH}).

In~\cite{BPS} we proved that $L$ allows for simultaneous extensions of states
provided $L$ has an abundance of two-valued states: for any $u\not\le v$ there is a
two-valued state $s$ with $s(u)=1$ and $s(v)=0$ (equivalently, $L$ is
set-representable). We also observed that the weaker property of being
\emph{$0$--$1$ distinguishing}, in which $s$ is not required to be two-valued, is
necessary, and we conjectured that it is also sufficient. The evidence was twofold:
the case $A=B$, and a finite, non-set-representable, $0$--$1$ distinguishing logic
which was verified to allow for simultaneous extensions of states.

In this note we confirm the conjecture: a logic allows for simultaneous extensions
of states if and only if it is $0$--$1$ distinguishing (Theorem~\ref{thm:main}).

Our approach is combinatorial and relies on Gale's supply--demand
theorem~\cite{Gale}.

The paper is organized as follows. Section~\ref{sec:prelim} collects the
definitions. Section~\ref{sec:gale} recalls the supply--demand theorem.
Section~\ref{sec:main} contains the main result, Theorem~\ref{thm:main}, and
Section~\ref{sec:cons} lists some consequences. We close with a few remarks and open
questions in Section~\ref{sec:concl}.

\section{Preliminaries}\label{sec:prelim}

\begin{definition}
A \emph{quantum logic} (a \emph{logic}, for short) is a quintuple
$(L,\le,{}',0,1)$, where $(L,\le)$ is a partially ordered set with a least element
$0$ and a greatest element $1\ne 0$, and ${}'\colon L\to L$ is a mapping such that
for all $a,b\in L$:
\begin{enumerate}[label=\textup{(\roman*)}]
\item $a\le b$ implies $b'\le a'$;
\item $a''=a$;
\item $a\vee a'=1$ and $a\wedge a'=0$;
\item if $a\le b'$, then the supremum $a\vee b$ exists in $L$;
\item if $a\le b$, then $b=a\vee(b\wedge a')$ \emph{(orthomodular law)}.
\end{enumerate}
\end{definition}

In other words, a logic is an orthomodular poset. For $a,b\in L$ we write $a\perp b$
(and say that $a,b$ are \emph{orthogonal}) if $a\le b'$, and $a\nperp b$ otherwise.
It is well known that every finite family $a_1,\dots,a_n$ of pairwise orthogonal
elements of $L$ has a supremum $a_1\vee\dots\vee a_n$ in $L$
(see e.g.~\cite{PtakPulmannova}).

\begin{definition}
A subset $A\subseteq L$ is a \emph{Boolean subalgebra} of $L$ if $0,1\in A$, $A$ is
closed under ${}'$, for any $a,b\in A$ the supremum $a\vee b$ exists in $L$ and
belongs to $A$, and $(A,\le,{}',0,1)$ with these operations is a Boolean algebra.
\end{definition}

Thus a Boolean subalgebra carries the operations inherited from $L$. In particular,
if $A$ is a finite Boolean subalgebra with atoms $\alpha_1,\dots,\alpha_m$, then the
atoms are pairwise orthogonal in $L$, every element of $A$ is the join in $L$ of the
atoms of $A$ below it, and $\alpha_1\vee\dots\vee\alpha_m=1$. Every finite subset of a
Boolean subalgebra $A$ is contained in a finite Boolean subalgebra of $A$ (the one it
generates), which is again a Boolean subalgebra of $L$.

\begin{definition}
A \emph{state} on a logic $L$ is a mapping $s\colon L\to[0,1]$ such that $s(1)=1$
and $s(a\vee b)=s(a)+s(b)$ whenever $a\perp b$. A state is \emph{two-valued} if it
takes only the values $0$ and $1$. The set of all states on $L$ is denoted by
$\St(L)$.
\end{definition}

Every state $s$ satisfies $s(a')=1-s(a)$, is monotone ($a\le b$ implies
$s(a)\le s(b)$, by the orthomodular law), and is additive on finite orthogonal
families. Since a Boolean algebra is a logic, states on Boolean subalgebras of $L$ are
defined as well. The set $\St(L)$ is a convex subset of $[0,1]^L$, and it is closed in
the product topology, being defined by conditions involving finitely many
coordinates at a time. By Tychonoff's theorem, $\St(L)$ is compact, and for each
$u\in L$ the evaluation map $s\mapsto s(u)$ is continuous on $\St(L)$.

\begin{definition}\label{def:wc}
Let $A,B$ be Boolean subalgebras of $L$ and let $s_1\in\St(A)$, $s_2\in\St(B)$.
\begin{enumerate}[label=\textup{(\alph*)}]
\item The quadruple $A,B,s_1,s_2$ is \emph{well conditioned} if
  \begin{enumerate}[label=\textup{(\arabic*)}]
  \item $a\in A$, $b\in B$ and $a\ge b$ imply $s_1(a)\ge s_2(b)$, and
  \item $c\in A$, $d\in B$ and $c\le d$ imply $s_1(c)\le s_2(d)$.
  \end{enumerate}
\item The quadruple $A,B,s_1,s_2$ is \emph{simultaneously extensible} if there is a
  state $s\in\St(L)$ such that $s(a)=s_1(a)$ for all $a\in A$ and $s(b)=s_2(b)$ for
  all $b\in B$.
\item The logic $L$ \emph{allows for simultaneous extensions of states} if every
  well-conditioned quadruple $A,B,s_1,s_2$ in $L$ is simultaneously extensible.
\end{enumerate}
\end{definition}

Since states are monotone, every simultaneously extensible quadruple is well
conditioned. Note also that well-conditioning forces $s_1=s_2$ on $A\cap B$.

\begin{lemma}\label{lem:wc}
Let $A,B$ be Boolean subalgebras of $L$, $s_1\in\St(A)$ and $s_2\in\St(B)$. The
following conditions are equivalent:
\begin{enumerate}[label=\textup{(\roman*)}]
\item $A,B,s_1,s_2$ is well conditioned;
\item condition \textup{(2)} of Definition~\ref{def:wc}(a) holds;
\item $s_1(x)+s_2(y)\le1$ whenever $x\in A$, $y\in B$ and $x\perp y$.
\end{enumerate}
\end{lemma}

\begin{proof}
For $x\in A$ and $y\in B$ we have $x\perp y$ iff $x\le y'$, and $y'\in B$,
$s_2(y')=1-s_2(y)$. Hence (2) is equivalent to (iii). Similarly, $a\ge b$ iff
$a'\le b'$ with $a'\in A$, $b'\in B$, so (1) is equivalent to (2).
\end{proof}

\begin{definition}
A logic $L$ is \emph{$0$--$1$ distinguishing} if for any $u,v\in L$ with
$u\not\le v$ there is a state $s\in\St(L)$ with $s(u)=1$ and $s(v)=0$.
Equivalently, for any $u,v\in L$ with $u\nperp v$ there is $s\in\St(L)$ with
$s(u)=s(v)=1$.
\end{definition}

If the state $s$ above can always be chosen two-valued, then $L$ is
set-representable, and conversely (cf.~\cite{BPS,PtakConcrete}). The class of
$0$--$1$ distinguishing logics is strictly larger: \cite{BPS} contains a finite
orthomodular lattice which is $0$--$1$ distinguishing but not set-representable.

\section{The supply--demand theorem}\label{sec:gale}

The following is a special case of Gale's supply--demand theorem~\cite{Gale}, a
continuous version of Hall's marriage theorem. For the reader's convenience we derive
it from the max-flow min-cut theorem~\cite{FF}.

\begin{lemma}\label{lem:gale}
Let $a_1,\dots,a_m\ge0$ and $b_1,\dots,b_n\ge0$ be reals with
$\sum_i a_i=\sum_j b_j=1$, and let $E\subseteq\{1,\dots,m\}\times\{1,\dots,n\}$. For
$I\subseteq\{1,\dots,m\}$ let $N(I)=\{j\mid (i,j)\in E\text{ for some } i\in I\}$.
Then there exist numbers $\lambda_{ij}\ge0$, $(i,j)\in E$, such that
\begin{equation}\label{eq:marg-gen}
\sum_{j:\,(i,j)\in E}\lambda_{ij}=a_i\quad(i\le m),\qquad
\sum_{i:\,(i,j)\in E}\lambda_{ij}=b_j\quad(j\le n),
\end{equation}
if and only if
\begin{equation}\label{eq:hall-gen}
\sum_{i\in I}a_i\le\sum_{j\in N(I)}b_j\qquad\text{for every } I\subseteq\{1,\dots,m\}.
\end{equation}
\end{lemma}

\begin{proof}
Necessity: if \eqref{eq:marg-gen} holds, then
$\sum_{i\in I}a_i=\sum_{i\in I}\sum_{j}\lambda_{ij}\le\sum_{j\in N(I)}\sum_i\lambda_{ij}
=\sum_{j\in N(I)}b_j$.

Sufficiency: consider the network with a source $o$, a sink $t$, vertices
$1,\dots,m$ and $1^*,\dots,n^*$, arcs $o\to i$ of capacity $a_i$, arcs $j^*\to t$ of
capacity $b_j$, and arcs $i\to j^*$ of infinite capacity for $(i,j)\in E$. Let $C$ be
a set of vertices with $o\in C$, $t\notin C$, whose cut has finite capacity, and let
$I=C\cap\{1,\dots,m\}$. Finiteness forces $j^*\in C$ for all $j\in N(I)$, so by
\eqref{eq:hall-gen} the capacity of the cut is at least
$\sum_{i\notin I}a_i+\sum_{j\in N(I)}b_j\ge\sum_{i\notin I}a_i+\sum_{i\in I}a_i=1$.
The cut $C=\{o\}$ has capacity $1$, so by the max-flow min-cut theorem there is a
flow of value $1$. It saturates all arcs leaving $o$ and entering $t$, and its values
$\lambda_{ij}$ on the arcs $i\to j^*$ satisfy \eqref{eq:marg-gen}.
\end{proof}

\section{The main result}\label{sec:main}

\begin{lemma}\label{lem:01}
Let $L$ be $0$--$1$ distinguishing and let $A,B$ be finite Boolean subalgebras of
$L$. Then every well-conditioned quadruple $A,B,s_1,s_2$ is simultaneously
extensible.
\end{lemma}

\begin{proof}
Let $\alpha_1,\dots,\alpha_m$ be the atoms of $A$ and $\beta_1,\dots,\beta_n$ the
atoms of $B$. Since $A$ and $B$ carry the operations of $L$, the atoms of $A$ (resp.\
$B$) are pairwise orthogonal in $L$, every element of $A$ (resp.\ $B$) is an
orthogonal join in $L$ of atoms of $A$ (resp.\ $B$), and
$\bigvee_i\alpha_i=\bigvee_j\beta_j=1$.

\smallskip
\emph{Step 1: a state for each pair of atoms.}
Call $(i,j)$ an \emph{edge} if $\alpha_i\nperp\beta_j$, i.e.\ $\alpha_i\not\le\beta_j'$,
and let $E$ be the set of edges. For each edge, the $0$--$1$ distinguishing property
gives $t_{ij}\in\St(L)$ with $t_{ij}(\alpha_i)=1$ and $t_{ij}(\beta_j')=0$, i.e.\
$t_{ij}(\beta_j)=1$. For $k\ne i$ we have $\alpha_i\perp\alpha_k$, so
$t_{ij}(\alpha_i)+t_{ij}(\alpha_k)=t_{ij}(\alpha_i\vee\alpha_k)\le1$ and hence
$t_{ij}(\alpha_k)=0$. Analogously $t_{ij}(\beta_l)=0$ for $l\ne j$.

\smallskip
\emph{Step 2: mixing.}
Suppose there are numbers $\lambda_{ij}\ge0$, $(i,j)\in E$, such that
\begin{equation}\label{eq:marg}
\sum_{j}\lambda_{ij}=s_1(\alpha_i)\quad(i\le m),\qquad
\sum_{i}\lambda_{ij}=s_2(\beta_j)\quad(j\le n),
\end{equation}
the sums running over edges. Then $\sum_{(i,j)\in E}\lambda_{ij}=\sum_i s_1(\alpha_i)=1$, so
$s=\sum_{(i,j)\in E}\lambda_{ij}t_{ij}$ is a convex combination of states and
$s\in\St(L)$. By Step~1, $s(\alpha_k)=\sum_{j}\lambda_{kj}=s_1(\alpha_k)$ for every
$k$, and since every element of $A$ is an orthogonal join of atoms of $A$, $s=s_1$ on
$A$. Analogously $s=s_2$ on $B$.

\smallskip
\emph{Step 3: existence of $\lambda$.}
By Lemma~\ref{lem:gale}, applied to $a_i=s_1(\alpha_i)$ and $b_j=s_2(\beta_j)$ (both
families sum up to $1$), numbers $\lambda_{ij}\ge0$ satisfying~\eqref{eq:marg} exist if
and only if
\begin{equation}\label{eq:hall}
\sum_{i\in I}s_1(\alpha_i)\le\sum_{j\in N(I)}s_2(\beta_j)
\qquad\text{for every } I\subseteq\{1,\dots,m\},
\end{equation}
where $N(I)=\{j\mid (i,j)\in E\text{ for some } i\in I\}$.
Fix $I$ and put $x=\bigvee_{i\in I}\alpha_i\in A$ and $y=\bigvee_{j\in N(I)}\beta_j\in B$.
If $j\notin N(I)$, then $\alpha_i\le\beta_j'$ for all $i\in I$, hence $x\le\beta_j'$,
i.e.\ $\beta_j\le x'$. Consequently $y'=\bigvee_{j\notin N(I)}\beta_j\le x'$, i.e.\
$x\le y$. Since $x\in A$, $y\in B$ and the quadruple is well conditioned,
$s_1(x)\le s_2(y)$, which is exactly~\eqref{eq:hall}.
\end{proof}

\begin{remark}
Conversely, \eqref{eq:hall} for all $I$ implies condition (2) of
Definition~\ref{def:wc}(a) for elements of $A$ and $B$ (take $I=\{i\mid\alpha_i\le c\}$
and note that $N(I)\subseteq\{j\mid\beta_j\le d\}$ when $c\le d$, as
$\alpha_i\le c\le d$ and $\beta_j\le d'$ would give $\alpha_i\perp\beta_j$). Thus, for
finite $A$ and $B$, well-conditioning is precisely Hall's condition for the bipartite
non-orthogonality graph between the atoms of $A$ and the atoms of $B$, weighted by
$s_1$ and $s_2$.
\end{remark}

\begin{corollary}\label{cor:01}
If $L$ is $0$--$1$ distinguishing, then $L$ allows for simultaneous extensions of
states.
\end{corollary}

\begin{proof}
Let $A,B,s_1,s_2$ be well conditioned, and let $\mathcal{P}$ be the set of pairs
$(F,G)$ of finite Boolean subalgebras $F\subseteq A$, $G\subseteq B$, directed by
componentwise inclusion. For $(F,G)\in\mathcal{P}$, the quadruple
$F,G,s_1|_F,s_2|_G$ is well conditioned, so Lemma~\ref{lem:01} gives
$v_{F,G}\in\St(L)$ extending $s_1|_F$ and $s_2|_G$. Since $\St(L)$ is compact, the
net $(v_{F,G})_{(F,G)\in\mathcal{P}}$ has a cluster point $t\in\St(L)$. For $u\in A$
we have $v_{F,G}(u)=s_1(u)$ whenever $u\in F$, i.e.\ eventually, and evaluation at
$u$ is continuous on $\St(L)$; hence $t(u)=s_1(u)$. Analogously $t=s_2$ on $B$.
\end{proof}

The converse is the observation made in~\cite{BPS}; we include the short argument,
covering also the degenerate cases.

\begin{proposition}\label{prop:nec}
If $L$ allows for simultaneous extensions of states, then $L$ is $0$--$1$
distinguishing.
\end{proposition}

\begin{proof}
Let $u,v\in L$ with $u\not\le v$. Put $A=\{0,u,u',1\}$ and $B=\{0,v,v',1\}$; these are
Boolean subalgebras of $L$ (with two elements if $u=1$, resp.\ $v=0$; note $u\ne0$ and
$v\ne1$). Let $s_1$ be the two-valued state on $A$ with $s_1(u)=1$, and $s_2$ the
two-valued state on $B$ with $s_2(v)=0$. We check condition (iii) of
Lemma~\ref{lem:wc}. Let $x\in A$, $y\in B$, $x\perp y$ and suppose
$s_1(x)+s_2(y)>1$. Then $s_1(x)=s_2(y)=1$, so $x\in\{u,1\}$ and $y\in\{v',1\}$. As
$x\le y'$, this gives $u\le x\le y'\le v$, a contradiction. Hence $A,B,s_1,s_2$ is
well conditioned, and a common extension $s\in\St(L)$ satisfies $s(u)=1$ and
$s(v)=0$.
\end{proof}

Corollary~\ref{cor:01} and Proposition~\ref{prop:nec} together give the main
result of this paper:

\begin{theorem}\label{thm:main}
For a logic $L$ the following conditions are equivalent:
\begin{enumerate}[label=\textup{(\roman*)}]
\item $L$ allows for simultaneous extensions of states;
\item $L$ is $0$--$1$ distinguishing;
\item for any $u,v\in L$ with $u\nperp v$ there is $s\in\St(L)$ with $s(u)=s(v)=1$.
\end{enumerate}
\end{theorem}

\section{Consequences}\label{sec:cons}

\begin{corollary}\label{cor:cons}
\leavevmode
\begin{enumerate}[label=\textup{(\alph*)}]
\item Every set-representable logic allows for simultaneous extensions of states
  \textup{(}this is the main result of~\cite{BPS}\textup{)}. In particular, every
  compatibility regular logic does \textup{(}by~\cite{NavaraPtak}, such logics are
  set-representable\textup{)}.
\item Every Boolean algebra allows for simultaneous extensions of states.
\item If $L$ is $0$--$1$ distinguishing and $A$ is a Boolean subalgebra of $L$,
  then every state on $A$ extends to a state on $L$.
\end{enumerate}
\end{corollary}

\begin{proof}
(a) In a set-representable logic, a point of $u\setminus v$ defines a two-valued state
separating $u\not\le v$; apply Theorem~\ref{thm:main}.
(b) If $u\not\le v$ in a Boolean algebra, then $u\wedge v'\ne0$, and an ultrafilter
containing $u\wedge v'$ yields a two-valued state $s$ with $s(u)=1$, $s(v)=0$.
(c) Take $B=A$ and $s_2=s_1$.
\end{proof}

Since the proof of Lemma~\ref{lem:01} does not rely on the Boolean case, part (b)
gives an independent proof of the classical result on simultaneous extensions of
finitely additive measures on Boolean algebras \cite[Th.~3.6.1]{RaoRao}
(cf.~\cite{HornTarski}).

\begin{remark}
For $A=B$ and $s_1=s_2$ one may take the diagonal solution
$\lambda_{ii}=s_1(\alpha_i)$ in Step~2 of the proof of Lemma~\ref{lem:01}, so only
states $t_{ii}$ with $t_{ii}(\alpha_i)=1$ are needed. Hence in (c) it suffices to
assume that for every $u\ne0$ there is $s\in\St(L)$ with $s(u)=1$. For $A\ne B$ the
new ingredient is that the states $t_{ij}$ have to take the value $1$ at two
non-orthogonal elements simultaneously.
\end{remark}

\begin{remark}\label{rem:LH}
Let $H$ be a Hilbert space with $\dim H\ge3$ and let $p,q$ be distinct,
non-orthogonal one-dimensional projections. By Gleason's theorem~\cite{Gleason},
every state $s$ on $L(H)$ is given by a density operator, and $s(p)=1$ forces $s$ to
be the vector state of the range of $p$, whence $s(q)>0$. Thus $p\not\le q'$, yet no
state satisfies $s(p)=1$ and $s(q')=0$. By Theorem~\ref{thm:main}, $L(H)$ does not
allow for simultaneous extensions of states.
\end{remark}

\section{Conclusion}\label{sec:concl}

We have shown that the simultaneous extension property for pairs of states on
Boolean subalgebras is governed by a single, purely state-theoretic condition: a
logic allows for simultaneous extensions of states exactly when its state space is
$0$--$1$ distinguishing. This answers the question left open in~\cite{BPS} and
subsumes the earlier sufficient conditions (two-valued states, set-representability,
compatibility regularity), as well as the Boolean case. The proof is short and
combinatorial: for finite subalgebras, well-conditioning is precisely Hall's
condition for a transportation problem on the non-orthogonality graph between atoms,
and compactness of the state space handles the infinite case.

Several questions remain. First, the result does not extend to more than two
subalgebras, not even for Boolean $L$: in the power set of $\{1,2,3\}$, the
subalgebras generated by $\{1\}$, $\{2\}$ and $\{3\}$, with states giving each of
these singletons the value $\frac12$, are pairwise well conditioned and pairwise
extensible, but admit no common extension. It would be interesting to identify the
right compatibility condition for finitely many subalgebras of a logic. Second, one
may ask for an analogue for $\sigma$-additive states on $\sigma$-logics, where the
compactness argument is no longer available. Finally, it is natural to ask what can
be said when $A$ and $B$ are not Boolean, e.g.\ when they are arbitrary sub-logics
of $L$.


\end{document}